\documentclass{article}

\usepackage{arxiv}
\usepackage[utf8]{inputenc} 
\usepackage[T1]{fontenc}    
\usepackage{url}            
\usepackage{booktabs}       
\usepackage{amsfonts}       
\usepackage{amsmath}
\usepackage{microtype}      
\usepackage{graphicx}
\usepackage[table]{xcolor}  
\usepackage{tabularx}
\usepackage{longtable}      
\usepackage[section]{placeins} 
\usepackage[font=small,labelfont=bf,labelsep=period]{caption}
\usepackage[numbers,square,sort&compress]{natbib}
\usepackage{hyperref}       
\usepackage{doi}

\hypersetup{colorlinks=true, linkcolor=blue!50!black, citecolor=blue!50!black, urlcolor=blue!50!black}

\newcolumntype{L}{>{\raggedright\arraybackslash}X}
\newcommand{\rowsep}{\arrayrulecolor{black!30}\specialrule{0.3pt}{2pt}{2pt}\arrayrulecolor{black}}  
\newcommand{\tabnote}[1]{\par\smallskip\begin{minipage}{\linewidth}\footnotesize\raggedright #1\end{minipage}}

\title{Peer-review rationing at AI and computer-science conferences: policy trends, 2023--2026}

\newcommand{\orcid}[1]{\href{https://orcid.org/#1}{\includegraphics[scale=0.06]{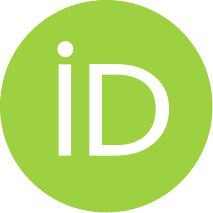}}\hspace{1mm}}

\author{%
  \orcid{0000-0002-1591-0467}Alfredo Madrid-Garc\'{\i}a\textsuperscript{1,*} \And
  \orcid{0000-0002-3221-2185}Lifeng Han\textsuperscript{2} \And
  \orcid{0009-0005-8198-3356}Miguel Rujas\textsuperscript{3} \And
  \orcid{0000-0001-5070-4178}Beatriz Merino-Barbancho\textsuperscript{1}
}

\date{%
  \small
  \textsuperscript{1}Independent researcher, Madrid, Spain\\
  \textsuperscript{2}Leiden Institute of Advanced Computer Science (LIACS), Leiden University, Leiden, The Netherlands\\
  \textsuperscript{3}Escuela T\'ecnica Superior de Ingenieros de Telecomunicaci\'on, Universidad Polit\'ecnica de Madrid, Madrid, Spain\\[4pt]
  \textsuperscript{*}Corresponding author: Alfredo Madrid-Garc\'{\i}a, Madrid, Spain. E-mail: \href{mailto:fredymad@msn.com}{\texttt{fredymad@msn.com}}%
}

\renewcommand{\headeright}{A Preprint}
\renewcommand{\undertitle}{A Preprint}
\renewcommand{\shorttitle}{Peer-review rationing at AI and computer-science conferences}

\hypersetup{
  pdftitle={Peer-review rationing at AI and computer-science conferences: policy trends, 2023\textendash 2026},
  pdfsubject={cs.DL, cs.CY, cs.AI},
  pdfauthor={Alfredo Madrid-Garc\'{\i}a, Lifeng Han, Miguel Rujas, Beatriz Merino-Barbancho},
  pdfkeywords={peer review, artificial intelligence, generative AI, large language models},
}

\begin{document}
\maketitle

\begin{abstract}
Submissions to artificial intelligence (AI) and computer-science conferences have outgrown the pool of qualified reviewers, and venues have responded with rules that ration peer review. We catalogued these rules from the official pages of 27 conference series, covering every edition from 2023 to 2026 and the 2027 editions where available. One language model (GPT-6.1 Sol) located the official pages, read each edition twice, and extracted every rule with a verbatim quotation. Code checked each quotation against its source, another model (Jev 1.14) re-examined each rule, and one author checked a supporting quotation for each measure in each edition. The analysis covers 2,936 policy records and 117 institution-editions. The rules work in three ways. They limit demand for review, require authors to supply reviews, or reduce or reorganise the human reading each submission gets. The newer measures are submission caps, fees or lotteries, reviewing obligations, sanctions on papers when their authors fail to review, and AI-assisted evaluation. The share of editions using at least one of them rose from 44\% in 2023 to 72\% in 2026. Over the same period, sanctions went from 12\% to 52\% of editions, and per-author caps from 12\% to 36\%.
\end{abstract}

\keywords{peer review \and artificial intelligence \and generative AI \and large language models}

\section{Introduction}\label{sec:intro}

Leading artificial intelligence (AI) conferences have revised their submission policies to address rising submission volumes and shortages of qualified reviewers~\citep{Church2026}. At ICLR, programme chairs reported 2,594 submissions in 2020~\citep{Mohamed2019} and 19,525 valid, format-compliant submissions in 2026~\citep{ICLR2026chairs}. NeurIPS received 9,467 full main-track submissions in 2020~\citep{NeurIPS2020chairs} and 30,709 valid main-track submissions in 2026~\citep{RIKENAIP2026}. ICML reported 4,990 submissions in 2020~\citep{Stelmakh2020} and 23,918 main-track submissions in 2026~\citep{Kim2026}. AAAI's reported count rose from 7,737 to 23,680 over the same period~\citep{Church2026}. For ICLR 2027, about 62,000 abstracts had been registered by September 2026~\citep{SinghChawla2026,Khalil2026}.

Generative AI may contribute to this growth because it reduces the effort needed to produce manuscripts while assessing their claims still requires substantial expert time~\citep{Wang2026,Gartenberg2026}. However, the trend was established before ChatGPT. ICLR's submissions grew from 490 in 2017~\citep{Khalil2026} to 3,391 in 2022~\citep{ICLR2022factsheet}, and Scopus and Web of Science indexed about 47\% more articles in 2022 than in 2016~\citep{Hanson2024}.

As submission volumes rise, venues are taking different approaches to allocating qualified reviewers' time. In September 2026, ACL Rolling Review (ARR) announced that authors must nominate a qualified reviewer or area chair. Submissions without a nominee enter a lottery for any remaining review capacity~\citep{ARR2026}. ICLR 2027 allows each author at most one submission on which none of the authors qualifies as a reciprocal reviewer~\citep{Andreas2026}. Other venues are experimenting with AI-assisted assessment. AAAI-26 added an AI-generated review alongside human reviews~\citep{Biswas2026}, while AISTATS plans to use AI to assess factual correctness without assigning a score. Human reviewers will see that assessment during the discussion phase~\citep{AISTATS2027cfp}.

Prior work has proposed mechanisms to strengthen reviewer incentives and accountability~\citep{Kim2025}, as well as broader reforms to conference organisation~\citep{Chen2025}. Other studies have examined submission quota design~\citep{Lawford2026,Shah2026} and algorithms for enforcing author limits through desk rejection~\citep{Li2025}, and the effects and risks of AI use in peer review~\citep{Kim2026,Biswas2026,Baumann2026}. A simulation study has compared limits on who may submit with a staged review process~\citep{Arbuzov2026}, and other studies have measured how consistently AI reviewers score the same paper~\citep{Yang2026} and how many deliberately introduced errors they detect~\citep{Zubeldia2026}. A comparison of the generative-AI policies of 64 computer-science conferences over two consecutive years found that the share with such a policy rose from 28\% to 50\%~\citep{Nahar2025}. More recent surveys have documented AI-disclosure and reviewer-facing policies at leading computer-science conferences~\citep{Mohapatra2026,Fichtl2026}. Work on AAAI-26 has also examined the detection of dual submissions and the need for coordination across venues~\citep{Wagstaff2026}. A model of journal submission fees illustrates how fees at one journal may redirect submissions to others without reducing overall demand for peer review~\citep{Fourie2026}.

Drawing on prior work on reviewing capacity, incentives, automation and research integrity~\citep{Hanneke2026,Gartenberg2026,Wang2026,Bergstrom2026,Fourie2026}, we propose an operational framework for comparing documented policies across conferences and editions. We analyse these policies as ways of rationing limited expert reviewing capacity, distinguishing three levers through which policies seek to manage that capacity. These are limiting demand for review, requiring authors to contribute reviews, and reducing or reorganising the human work required per submission through measures such as triage or AI assistance (Table~\ref{tab:1}). We organise the measures into five policy groups, which are further divided into nine analytical categories:

\begin{itemize}
\item \textbf{Caps, fees and lotteries}: limits on submissions per author, including stricter caps for newcomers, and fees, lotteries or random rejection to control entry to review (first lever).
\item \textbf{Reviewing obligations}: requirements for authors to review, with sanctions on their submissions for non-compliance (second lever).
\item \textbf{Triage and AI-assisted evaluation}: early screening, staged review, reduced rebuttal and AI tools used by reviewers or chairs, or to generate reviews (third lever).
\item \textbf{Integrity screening}: checks for AI-generated text, fabricated references, duplicates and prompt injection, which filter out submissions before review and automate part of the checking (first and third levers).
\item \textbf{Cross-venue coordination}: shared submission data, transferred reviews and Findings tracks, which reuse reviewing done elsewhere or in earlier cycles (first and third levers).
\end{itemize}

Using this framework, we catalogued policies published on the official pages of AI and computer-science conference series from 2023 to 2026, and we report 2027 separately as provisional.

The study aims (1) to propose an operational framework of five policy groups and nine analytical categories; (2) to characterise the documented measures and describe how their categories are distributed across conferences; and (3) to examine how their documented presence changed over time.

\section{Methods}\label{sec:methods}

\begin{figure}[tbp]
\centering
\includegraphics[width=\linewidth]{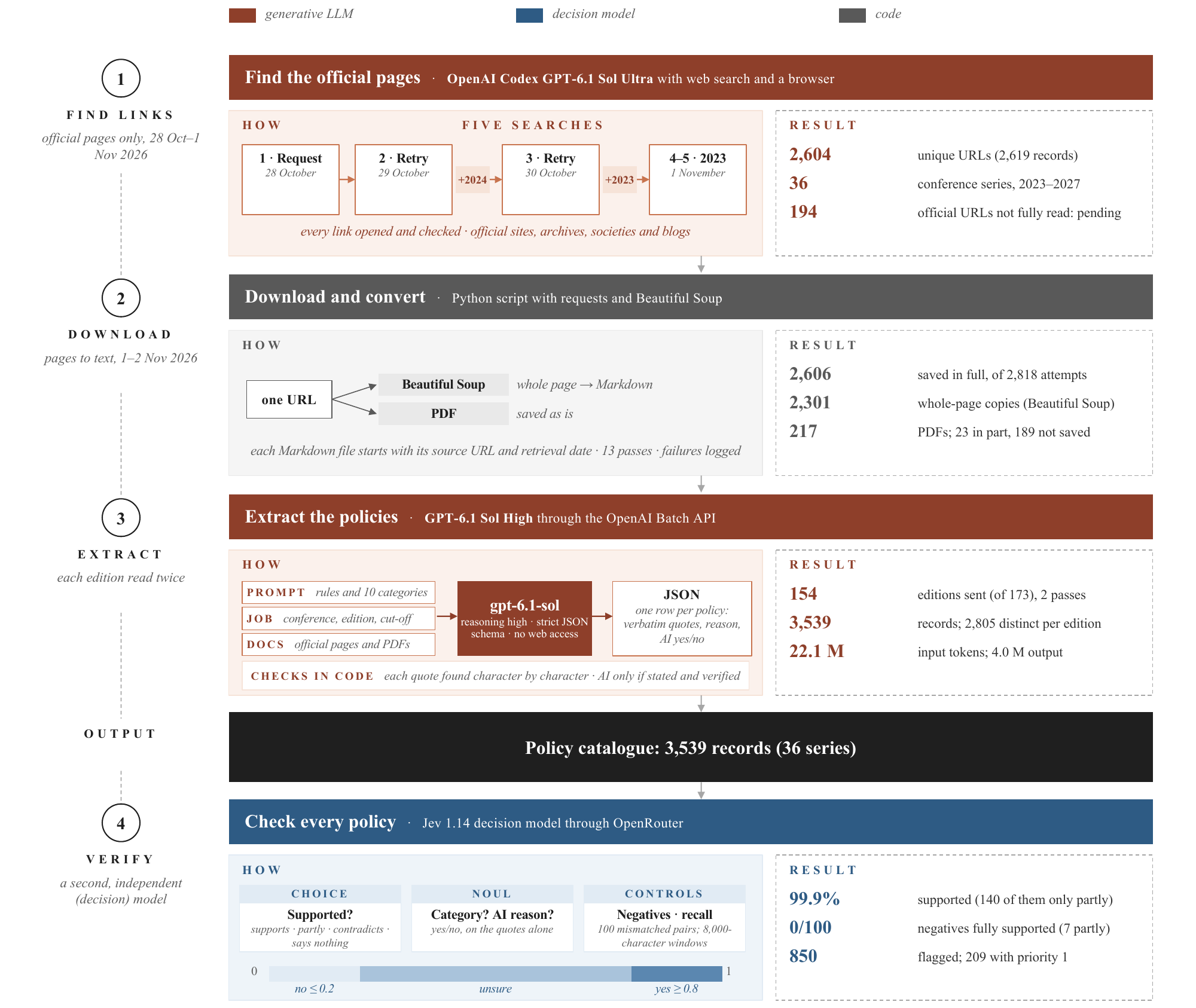}
\caption{Study workflow. GPT-6.1 Sol Ultra searched the web for official pages; the pages were downloaded and converted to text; GPT-6.1 Sol High extracted the policies in two independent passes, and code checked every quotation. An independent decision model re-examined each policy.}\label{fig:1}
\end{figure}

Figure~\ref{fig:1} summarises the study workflow.

\textbf{Coding framework.} We coded each policy into one or more of nine categories of rationing measure, or into a residual category of other rules (Table~\ref{tab:1}). The categories and their criteria were fixed in the extraction prompt (step 3, Figure~\ref{fig:1}), and the independent check asked about the same categories (step 4, Figure~\ref{fig:1}).

\begin{table}[tbp]
\caption{Categories of rationing measures. Levers: 1, limit demand for review; 2, require authors to supply reviews; 3, reduce or reorganise the human reading each submission receives.}\label{tab:1}
\centering\small
\setlength{\tabcolsep}{4pt}
\begin{tabularx}{\linewidth}{@{}>{\raggedright\arraybackslash}p{3.5cm}>{\raggedright\arraybackslash}p{3.7cm}L@{}}
\toprule
Group (lever) & Category & What counts\\
\midrule
Caps, fees and lotteries (1) & Per-author cap & A cap on submissions per author or submitter, including weighted quotas. Page limits are not caps.\\
 & Stricter limits for newcomers or first authors & A stricter cap or stricter access for newcomers, authors without earlier papers, or first authors.\\
 & Fee, lottery or random rejection & A fee to request review, a lottery for review, or random rejection to ration capacity. Not registration fees, publication charges or deterministic rejection above a quota.\\
\addlinespace[4pt]
Reviewing obligations (2) & Authors must review & Authors must or are expected to review, register as reviewers, be available if asked, or nominate a reciprocal reviewer. Not purely voluntary invitations.\\
 & Papers sanctioned for reviewing failures & Consequences for papers or authors when no reviewer is nominated or reviews are missing, late or poor. Not sanctions on the reviewer role alone.\\
\addlinespace[4pt]
Triage and AI-assisted evaluation (3) & Early triage, staged review, less rebuttal & Substantive screening before full review, review in stages, or a reduced or removed rebuttal or author discussion. Not ethics review of flagged papers or meetings on borderline papers, which add review.\\
 & AI review or AI tools for evaluators & AI used to review, or to help reviewers, chairs or editors. Not bans on AI, detection of AI, permissions for reviewers to use it or software that assigns papers to reviewers.\\
\addlinespace[4pt]
Integrity screening (1, 3) & Integrity screening & Checks or rejection rules for AI-generated text, fabricated references, duplicates, plagiarism or prompt injection. Not a disclosure requirement alone.\\
\addlinespace[4pt]
Cross-venue coordination (1, 3) & Cross-venue coordination & Shared submission or reviewer data, transferred reviews, resubmission routes that carry reviews, or Findings tracks drawn from the same review.\\
\addlinespace[4pt]
Residual: other rules on access to review (excluded) & Other & Other substantive rules on access to review, such as reviewer eligibility, ORCID requirements, waiting periods before resubmission or page limits justified by reviewing load.\\
\bottomrule
\end{tabularx}
\end{table}

\textbf{Venues and period.} The core comprises the seven conferences among Google Scholar Metrics' top 20 Artificial Intelligence publications by h5-index (NeurIPS, ICLR, ICML, AAAI, IJCAI, CoRL and AISTATS). We also included further machine-learning and AI conferences and the leading venues of six neighbouring areas of computing (natural language processing; computer vision and multimedia; data, web and information retrieval; robotics; speech; and human--computer interaction). Initially, the search covered 36 conference series and reviewing services across 2023--2027, 180 series--year combinations, seven of which had no edition (Supplementary Text, section~\ref{sec:S1}). The catalogue was frozen on 2 November 2026, so the 2027 editions cover only the rules published by then. It was built in three stages and checked in a fourth (Figure~\ref{fig:1}). The Supplementary Text describes the procedure and settings of each stage.

\textbf{Official sources.} GPT-6.1 Sol Ultra searched the web for the official pages of each edition, such as calls for papers, author and reviewer guidelines, FAQs, policy announcements and organisers' blogs, following five prompts (Supplementary Text, section~\ref{sec:S2}). Only official sources were accepted (Supplementary Text, sections~\ref{sec:S2} and~\ref{sec:S4}). Every link was programmatically opened to confirm its content and the edition it belongs to. The inventory has 2,619 records with 2,604 unique URLs, and a further 199 official links (194 unique URLs) that could not be fully read during the search (Supplementary Table 1; Supplementary Text, section~\ref{sec:S2}).

\textbf{Download.} A Python script attempted to download every URL in the inventory, 2,818 pages in all, with shared URLs saved separately for each conference. Web pages were saved as Markdown with Beautiful Soup and markdownify. PDFs and other files were saved unchanged. After repeated passes to address possible temporary connection problems, 2,606 pages were saved, 23 in part and 189 not at all, mostly because their sites blocked automated access, did not answer or needed JavaScript (Supplementary Table 2; Supplementary Text, section~\ref{sec:S3}).

\textbf{Policy extraction.} GPT-6.1 Sol High read the saved official pages of each edition and extracted every rule (Supplementary Text, section~\ref{sec:S4}). The model had no web access, limiting extraction to the downloaded official documents. Requests went through the OpenAI Batch API with Structured Outputs, which restrict the answer to a fixed schema. Each edition was read in two independent passes with the same prompt, and the two answers were merged by matching their quotations. For each policy, the model recorded its track and scope (paper tracks, workshops or other activities), a description, one or more of nine rationing categories or the residual category (Table~\ref{tab:1}), its strength (e.g., mandatory; discretionary), the reason the organisers give and whether that reason is generative AI, each supported by a verbatim quotation. Code checked every quotation character by character against the document it cites. A policy without a verified quotation was rejected, and a reason, or generative AI as the reason, counts only when its own quotation is verified. The 308 answers gave 3,539 policy records from 150 conference-editions; Supplementary Table 3 lists them all, each with its quotations and source URLs, and marks those of the series analysed (Supplementary Text, section~\ref{sec:S4}).

\textbf{Independent check.} Each policy was re-examined by Jev 1.14, a decision model from a different developer that returns typed answers with probabilities instead of text~\citep{Almeida2026}. Jev judged whether the quoted passage supports the policy, states it for the same track and people and applies to the edition, and whether it states each category, a reason and generative AI as the reason. One hundred policies paired with a passage from another edition served as negative controls, and every document was scanned for rules or reasons that the catalogue might have missed (the recall check). Jev's answers were used only in sensitivity analyses, never to recode the extraction (Supplementary Table 4; Supplementary Text, section~\ref{sec:S5}). One author then checked, for each measure in each edition, the quotation of a rule that sets it (Supplementary Text, section~\ref{sec:S5}).

\textbf{Series analysed.} Once the pages were downloaded and extracted, we restricted the analysis to the series with extracted rules for every edition from 2023 to 2026, the four complete years, or, for the biennial ECCV and ICCV, for both of their editions in those years; the 2027 editions were not required. Twenty-seven series meet the previous criteria, which make 26 institutions (ACL and ACL Rolling Review count once). Supplementary Table 5 lists every series and edition searched, whether it was analysed and why, with its pages, documents and policies, and summarises the selection by field (Supplementary Text, section~\ref{sec:S1}).

\textbf{Analysis.} The unit of analysis is the institution-edition, one conference series in one year. An edition has a measure if at least one of its policies sets it for the paper tracks; rules for workshops and other activities, voluntary and opt-in rules and rules coded only in the residual category are excluded. Denominators are the editions with at least one extracted policy. We call newer measures the per-author caps, stricter limits for newcomers, fees or lotteries, reviewing obligations, sanctions and AI-assisted evaluation, because integrity screening, triage and cross-venue coordination include long-standing rules, such as bans on dual submission and desk rejection. Change is measured as presence by year and as the first edition in which each series shows a measure. Trends are read on the complete years 2023--2026, and 2027 is reported as provisional. To characterise the measures, we gave Supplementary Table 3 to Claude Opus 5.5 Extra and asked it to identify the main groups. We then selected manually the conferences that illustrate each group in Table~\ref{tab:2}, and one author reviewed every measure and example.

\section{Results}\label{sec:results}

\textbf{Distinct measures.} Merged across tracks, editions and venues, the paper-track rules of the catalogue form 65 distinct measures (Table~\ref{tab:2}). Of these, 47 belong to the five groups of Table~\ref{tab:1} (6 in caps, fees and lotteries, 8 in reviewing obligations, 12 in triage and AI-assisted evaluation, 12 in integrity screening and 9 in cross-venue coordination) and 18 belong to its residual category of other rules on access to review.

\textbf{Corpus.} The 27 series analysed have 2,936 policy records and 117 institution-editions with at least one extracted policy, 25 in each year from 2023 to 2026 and 17 for 2027, whose rules were still being published at the cut-off (Supplementary Table 5). Of these records, 1,497 set one of the nine rationing measures for the paper tracks; the others govern workshops or other activities, are voluntary or opt-in, or set only other access rules. All but one of the 117 institution-editions had at least one rationing measure.

\textbf{Which measures, and how their documented presence changed.} Integrity screening and early triage were already widespread in 2023 (84\% and 68\% of editions; 100\% and 84\% in 2026), partly through long-standing rules such as bans on dual submission and desk rejection (Supplementary Table 6). The newer measures became more common. The share of editions with a submission cap, a fee or lottery, a reviewing obligation, a sanction or AI-assisted evaluation rose from 44\% in 2023 to 72\% in 2026, and to 82\% of the editions that had published their 2027 rules. Sanctions on papers for reviewing failures rose most, from 12\% to 52\% of editions, followed by per-author caps, from 12\% to 36\%, obligations for authors to review, from 40\% to 64\%, and AI-assisted evaluation, from 0\% to 8\%; fees, lotteries or random rejection appeared in 2026 (8\%). Among the 24 institutions held every year, the newer measures rose from 42\% to 71\%. The mix of measures differed across conferences (Supplementary Table 7). Integrity screening appeared at all 26 institutions and early triage at 24, but per-author caps at 14, stricter limits for newcomers or first authors at 6 and fees, lotteries or random rejection at 4.

Some measures were in place from the start. AAAI, IJCAI and WSDM already capped submissions in 2023, all since before ChatGPT's release~\citep{Li2025}; CVPR and ICCV set 25-paper caps for their 2025 meetings. Most series first documented their per-author caps, sanctions and AI tools after 2023, whereas most of those with integrity screening, triage or cross-venue coordination already had them in 2023.

\textbf{Robustness and verification.} Jev judged all 1,497 rationing policies supported by their source passage, 90 of them only partly. Counting a category only where Jev confirms it gives the same rise of the newer measures (from 44\% to 72\%) but halves the share with cross-venue coordination, whose prevalence is therefore less certain. With the nine series left out added back (35 institutions), the newer measures rose from 38\% to 72\%, so the result changes little.

\begingroup
\small
\setlength{\tabcolsep}{4pt}
\begin{longtable}{@{}>{\raggedright\arraybackslash}p{10.2cm}>{\raggedright\arraybackslash}p{5.9cm}@{}}
\caption{Distinct policies governing access to peer review and the allocation of reviewing work at 27 conference series and reviewing services, 2023--2027. The 65 measures are an editorial grouping created by reviewing the paper-track rules of the series analysed in Supplementary Table 3. Equivalent rules across tracks, editions and venues were merged according to what the rule does, on whom it acts and at what stage of review. Types follow the five groups of Table~\ref{tab:1}; rules that fit none of them are listed under its residual category, which the analyses do not count.}\label{tab:2}\\
\toprule
Measure & Examples\\
\midrule
\endfirsthead
\multicolumn{2}{@{}l}{\emph{Table~\ref{tab:2} (continued)}}\\
\toprule
Measure & Examples\\
\midrule
\endhead
\midrule
\multicolumn{2}{r@{}}{\emph{Continued on next page}}\\
\endfoot
\bottomrule
\endlastfoot
\multicolumn{2}{@{}l}{\textbf{\emph{Caps, fees and lotteries}}}\\*
\textbf{Per-author submission cap.} Each author may appear on at most a fixed number of submissions per edition, per review cycle, per month or per volume, sometimes counted jointly across tracks or with co-located events. Particular tracks, special sessions, or student or short-paper categories can have separate, usually lower, limits, in some cases a single submission per author. Excess papers are usually desk-rejected, often in order of submission, although some rules only ask authors to reduce their submissions or state no sanction. & CVPR 2025 (25 papers per author); VLDB 2027 (two papers per month)\\
\rowsep
\textbf{Frozen or restricted author lists and single accounts.} Authors cannot be added or removed after submission or abstract registration, or changes need the chairs' approval and a justification, and each author may have to use a single account. Some rules link these restrictions to enforcing caps or quotas; others give different reasons, such as avoiding new conflicts of interest. & AISTATS 2027 (author list final at the abstract deadline); VLDB 2027 (single account, to enforce caps)\\
\rowsep
\textbf{Stricter limits for newcomers, unqualified teams or first authors.} Lower caps for authors without accepted papers at major venues, for submissions whose authors include no qualified reviewer, or for first-authored papers. & AISTATS 2027 (three for authors without a paper at a major venue); ICLR 2027 (one submission with no eligible reviewer)\\
\rowsep
\textbf{Seniority or expertise requirements for some tracks.} Certain tracks are open only to established researchers, or require the author team to include a recognised expert on the topic. & AAAI 2023 (Senior Member track: established researchers only); IJCAI 2026 (Survey track: a topic expert among the authors)\\
\rowsep
\textbf{Submission fee.} A per-paper charge that applies only when at least one author is also on another submission; the revenue goes to the reviewing community. & IJCAI 2026 (USD 100 per non-primary full paper); IJCAI 2027 (USD 100 unless the paper is primary)\\
\rowsep
\textbf{Lottery or random rejection.} Papers without a qualified reviewer, or above quota, compete in a lottery for spare review capacity; or over-quota submissions are desk-rejected at random. Deterministic rejection above a quota is not included. & ACL Rolling Review 2026 (lottery for spare capacity); ICLR 2027 (random desk rejection above quota)\\
\midrule
\multicolumn{2}{@{}l}{\textbf{\emph{Reviewing obligations}}}\\*
\textbf{All authors join the reviewer pool.} Submitting makes every (qualified) author a potential reviewer, who is required or expected to serve, in some rules only if asked by the chairs; being in the pool does not guarantee being assigned papers. & AAAI 2023 (all authors expected to join); CVPR 2027 (authors added automatically, review if invited)\\
\rowsep
\textbf{Reciprocal reviewer for each submission.} Each paper must, or is expected to, name at least one person who meets a publication threshold and agrees to review, often several papers; one person may cover only a limited number of submissions. The nominee is usually an author, but some rules have accepted a non-author, and service as an area chair or in another senior role can count instead. Exemptions may apply, for example when no author qualifies, and in some rules a nominee may decline. & ICML 2026 (one qualified author per submission, with exemptions); ACL Rolling Review 2025 (February cycle: non-author colleague accepted if no author qualifies)\\
\rowsep
\textbf{Reviewing load scaled to submissions.} Authors with many submissions owe more reviews or are enrolled automatically as reviewers, or each submission owes a fixed number of reviews, in some frameworks only as a recommendation. Service as an area chair, as another senior committee member or as a chair can earn credits towards this load. & ICLR 2026 (at least six reviews for authors on three or more submissions); CHI 2027 (four review slots per submission, with credits for committee service)\\
\rowsep
\textbf{Sponsoring service contributor.} Guaranteed review requires a qualified contributor, an author or a non-author who vouches for the paper's readiness and contributes a set amount of reviewing or equivalent senior service; each person may support only a limited number of submissions. Papers without such support enter a lottery for spare capacity. & ACL Rolling Review 2026 (each person supports at most two submissions)\\
\rowsep
\textbf{Desk rejection for missing reviewer commitments.} Papers are rejected when no qualified reviewer is nominated or registered, or when review slots are left unfilled. Exemptions may apply, and in some rules rejection is optional; one framework also requires it to be announced in advance. & ICLR 2026 (no author registered as a reviewer); AISTATS 2027 (optional, if no reciprocal reviewer is nominated)\\
\rowsep
\textbf{Sanctions on negligent reviewers' own papers.} Late, missing or `highly irresponsible' reviews or meta-reviews can lead to desk rejection of the reviewer's papers or to exclusion from the next cycle, often at the chairs' discretion and sometimes only after a warning or an oversight process. The sanction may reach all the reviewer's papers or only those they were nominated for. & CVPR 2026 (`highly irresponsible' reviews, after oversight); ICML 2026 (all papers of a negligent reviewer or area chair)\\
\rowsep
\textbf{Withheld reviews until reviewing is complete.} Reviewer-authors and their co-authors cannot see the reviews of their own papers until their assignments are complete, or until a fixed point before the rebuttal ends; in some rules, a reviewing failure hides them for the whole rebuttal. & NeurIPS 2025 (pilot; access restored two days before the rebuttal ends); KDD 2026 (reviews hidden during the rebuttal if a reviewer-author fails)\\
\rowsep
\textbf{Reduced quotas after reviewing failures.} When a nominated author fails to review or to provide requested information, every co-author's yearly submission cap is reduced by one. & VLDB 2027 (every co-author's yearly cap falls by one)\\
\midrule
\multicolumn{2}{@{}l}{\textbf{\emph{Triage and AI-assisted evaluation}}}\\*
\textbf{Two-phase review with early rejection.} Papers first receive a small number of reviews; those whose reviews are not positive enough are rejected without author response and the rest receive further reviews. & AAAI 2026 (two human reviews in Phase 1); IJCAI 2026 (summary rejection after two reviews)\\
\rowsep
\textbf{Early decisions before rebuttal.} After the initial reviews, chairs, or an algorithm using review scores, accept or reject many papers, and only the remainder reach rebuttal. Elsewhere, preliminary meta-reviews before the rebuttal indicate the likely outcome without being final decisions. & MICCAI 2024 (early decisions mainly algorithmic); NeurIPS 2026 (pilot; preliminary meta-reviews)\\
\rowsep
\textbf{Substantive desk rejection.} Chairs reject before full review papers that are unclear, cannot be meaningfully reviewed or have no realistic path to acceptance, sometimes only when several chairs agree. & CVPR 2027 (an expert cannot follow the paper); CHI 2027 (Assisted Desk Reject, with no realistic path to acceptance)\\
\rowsep
\textbf{Desk rejection for scope or missing requirements.} Out-of-scope papers, placeholder abstracts, and submissions lacking required evidence (deployment results, accessible datasets and code, a reproducibility discussion), a required section or a properly completed checklist are, or can be, rejected without review. Only rules that state this sanction are included; an obligation to file a form or checklist does not count by itself. & The Web Conference 2023 (out-of-scope or unresponsive submissions); ACL 2023 (no Limitations section)\\
\rowsep
\textbf{Rebuttal removed, replaced or restricted.} No rebuttal, an author survey in its place, an author response only by invitation, a single short response, length limits, no new experiments, or no reviewer discussion after the rebuttal. Some rules allow small exceptions for new experiments. & IJCAI 2023 (AI and Social Good track: no rebuttal); CoRL 2025 (one-page rebuttal, no new results)\\
\rowsep
\textbf{Staged review and limited revision rounds.} Revise-and-resubmit rounds, a single permitted revision, or a two-stage submission (a short first-stage paper, then the full paper). These stages can replace a rebuttal or coexist with an author-response period. & RSS 2027 (two-stage submission); VLDB 2024 (only one revision)\\
\rowsep
\textbf{Shepherding and individual verification of revisions.} Requested changes are checked by an assigned shepherd, a meta-reviewer or one original reviewer rather than through a new review by the full original team; final acceptance may depend on satisfactory completion of those changes. & VLDB 2024 (reported; Industrial track: one original reviewer as shepherd); SIGMOD 2025 (acceptance depends on shepherding requests)\\
\rowsep
\textbf{Reduced chair reviewing and meta-review requirements.} Some processes remove an additional chair review, waive certain meta-reviews, or ask chairs to rely primarily on existing reviews and author responses, reading the paper in detail only when necessary. & CHI 2027 (no second full review by an associate chair); MICCAI 2024 (no meta-reviews for early decisions)\\
\rowsep
\textbf{Lighter review for some tracks or streams.} Late-breaking work, posters, case studies, resubmission streams and journal routes receive fewer reviewers, light feedback, juried selection or expedited review. In regular tracks, some decisions may be taken with fewer reviews than planned. Some tracks add open community review and discussion before selection by a jury, which need not reduce the total reading. & CHI 2025 (Case Studies: lighter evaluation); AAAI 2026 (decisions possible with fewer reviews than planned)\\
\rowsep
\textbf{AI-generated reviews and summaries.} Venue-operated systems add an identified, non-decisional AI review to the human reviews, check every submission for factual errors, summarise the reviewer discussion for chairs, or give experimental feedback to authors who opt in. Visibility differs. Some outputs reach reviewers or chairs, while others are hidden from reviewers and area chairs and cannot inform decisions. These uses assist or supplement human reviewers and do not show a reduction in their work. & AAAI 2026 (pilot; one AI review in Phase 1); AISTATS 2027 (LLM check of factual correctness)\\
\rowsep
\textbf{AI-assisted policy screening with human confirmation.} Venue-operated tools, some rule-based and some using LLMs, flag potential violations of submission policies, scope and integrity requirements for examination by chairs. Automated flags do not themselves determine rejection; any rejection requires human confirmation. These tools also fall under integrity screening. & CHI 2027 (pilot; desk-reject support tool)\\
\rowsep
\textbf{Venue-provided LLM assistance for reviewers.} Feedback agents on reviews not yet released to authors, approved LLM tools inside the review platform, or randomised trials in which the venue provides LLM assistance to reviewers, whether deployed, piloted or opt-in. The judgement remains the reviewer's. & CVPR 2027 (approved tools in the review platform); ICLR 2025 (pilot; feedback agent on initial reviews)\\
\midrule
\multicolumn{2}{@{}l}{\textbf{\emph{Integrity screening}}}\\*
\textbf{Automated plagiarism and dual-submission screening.} Software checks for plagiarism and dual submission, such as plagiarism-detection software, title and abstract similarity or LLM checks, some documented as running before review. Some processes also state that people verify the flagged cases. & ICASSP 2027 (plagiarism software before peer review); AAAI 2026 (reported; title and abstract similarity and LLM check, verified by people)\\
\rowsep
\textbf{Prohibition of dual and previously published submissions.} Papers under review elsewhere, or already published or accepted in an archival venue, are ineligible throughout review; violations can lead to desk rejection, sometimes by every track involved. Exceptions can cover preprints, non-archival presentations and slightly overlapping review timelines. & ICLR 2027 (non-peer-reviewed postings allowed); CoRL 2026 (exception for overlapping timelines)\\
\rowsep
\textbf{Single-track submission.} A paper may be submitted to only one track or contribution type. Some rules also bar transfers or switches after submission; transfer bans are generally operational rules rather than integrity checks. & IJCAI 2024 (no parallel submission to another track); NeurIPS 2024 (no transfer from the main track to Datasets and Benchmarks)\\
\rowsep
\textbf{Overlapping submissions by the same authors.} Concurrent papers by overlapping author groups count as prior work and must cite each other, explain their differences or be supplied to reviewers. Failure to do so, thin slicing, near-duplicates or text reuse above a threshold can lead to rejection. & ICML 2026 (related submissions must cite each other); ACL Rolling Review 2026 (limit on reused text)\\
\rowsep
\textbf{Limits on AI-generated papers.} Bans on LLM-written text beyond editing, desk rejection for extensive undisclosed LLM use, and AI-text detectors that flag papers for chairs or set thresholds for desk rejection. Some venues run no automated checks and investigate only reported cases. & ICML 2023 (ban on text generated entirely by an LLM); NeurIPS 2026 (reported; Position track: detector thresholds for desk rejection)\\
\rowsep
\textbf{Fabricated references and other manifest fabrications.} Citations to non-existent work are grounds for (desk) rejection, increasingly checked automatically against bibliographic databases, with thresholds that vary. Some rules also cover obvious factual fabrications or fabricated data, whether or not AI produced them. & RSS 2027 (automated checks of references); CVPR 2027 (also obvious factual fabrications)\\
\rowsep
\textbf{Prompt-injection bans.} Hidden instructions aimed at LLM reviewers or tools can lead to desk rejection, sometimes of all the author's submissions. Hidden prompts meant only to detect reviewers' LLM use may be allowed. & ICML 2026 (may reach all the authors' submissions); AISTATS 2026 (prompts that only detect LLM use allowed)\\
\rowsep
\textbf{Policing LLM use in reviewing.} Bans or limits on reviewers' use of LLMs are enforced through detectors, hidden watermarks in submission PDFs and author reports of LLM-written reviews. Offending reviews can be removed or counted as missing, and their authors removed as reviewers. When the sanction falls on the reviewer's own papers, up to desk rejection, the rule is also a reviewing obligation. & ICML 2026 (reported; hidden phrases in PDFs, reviews removed); AISTATS 2027 (LLM reviews count as missing)\\
\rowsep
\textbf{Safeguards against collusion and assignment manipulation.} Detection of reviewer collusion and reciprocal review cycles, audits of the reviews concerned, automated conflict checks, rejection for false or incomplete conflict declarations, and monitoring of gift authorship. & AAAI 2027 (mutual-bidding cycles removed in matching); VLDB 2023 (desk rejection for undeclared or spurious conflicts)\\
\rowsep
\textbf{Monitoring of repeat low-quality submitters.} Statistics across review cycles, possibly gathered with related venues, identify accounts that systematically submit or endorse low-quality work. Cases can go to an ethics committee, and while they are examined the account's submissions may be desk-rejected for a limited period. The measure also involves triage and cross-venue coordination. & ACL Rolling Review 2026 (referral to the ethics committee, temporary desk rejection)\\
\rowsep
\textbf{Integrity committees and post-publication sanctions.} Dedicated ethics or oversight committees adjudicate misconduct. Investigations can continue after acceptance, and publication status can be revoked. These are enforcement provisions, distinct from screening before review and from ethics review of a paper's content. & SIGMOD 2026 (ethics committee for submissions and reviews); NeurIPS 2025 (publication status can be revoked)\\
\rowsep
\textbf{Bans from future submission.} Authors or reviewers can be barred from submitting to later editions. The trigger may be misconduct (plagiarism, collusion, fabricated citations, prohibited LLM use, breaches of caps or conflict rules) or, unrelated to integrity, failure to present an accepted paper. These bans are sanctions imposed after the fact. & CVPR 2024 (up to two years for showing a submission to an LLM); KDD 2026 (failure to present)\\
\midrule
\multicolumn{2}{@{}l}{\textbf{\emph{Cross-venue coordination}}}\\*
\textbf{Centralised reviewing service.} Papers are reviewed by a shared reviewing service and committed, with their reviews, to a participating venue, which takes its own decision; one cycle required a binding choice of venue at submission. & ACL Rolling Review 2026 (reviews committed to participating venues); EMNLP 2026 (venue declared at submission)\\
\rowsep
\textbf{Review transfer for rejected papers.} Papers rejected elsewhere enter with their previous reviews (fast tracks), sometimes subject to score thresholds; some routes still apply regular review. & AAAI 2023 (fast track for NeurIPS rejects above a score threshold); ICRA 2026 (IROS rejects, regular review)\\
\rowsep
\textbf{Review continuity across resubmissions.} Revised submissions retain previous reviewers or chairs where possible and link to earlier versions, reviews and explanations of changes, within one service or conference. New reviewing can focus on the revisions; newly assigned reviewers may receive earlier reviews only after submitting an independent assessment. & ACL Rolling Review 2026 (original reviewers where possible); KDD 2025 (`Resubmit' route within the same track)\\
\rowsep
\textbf{Findings tracks.} Papers not selected for the main proceedings can be published in Findings on the basis of the same review, usually within the same conference. & ACL 2024 (automatic consideration); WSDM 2027 (no separate submission)\\
\rowsep
\textbf{Journal--conference routes.} Journal papers are presented, in documented routes without new review, sometimes by invitation or up to a fixed capacity, or conference papers are reviewed through a journal process. & CHI 2027 (journal articles not re-reviewed); VLDB 2023 (research papers submitted through the journal)\\
\rowsep
\textbf{Disclosure of prior rejection.} Resubmissions must declare earlier submissions or rejections and, depending on the venue, supply the previous reviews or a summary of the criticisms and the changes made. A response letter may be optional, and this material may be limited to chairs or released only after reviewers submit their own reviews. & IJCAI 2023 (previous reviews, response optional); AISTATS 2023 (summary visible only to area chairs)\\
\rowsep
\textbf{Sharing submission data to detect dual submissions.} Titles, abstracts and authors are, or may be, shared with other venues, and violations are reported to them; some rules extend to reviews and to integrity investigations more generally. & SIGMOD 2026 (titles, abstracts and author lists); NeurIPS 2026 (misconduct investigations)\\
\rowsep
\textbf{Sharing reviewer records.} Reviewer identities with review-quality and timeliness statistics, or lists of ethics violators, may be passed to future venues. & CVPR 2025 (planned sharing of reviewer statistics); ICML 2026 (names of ethics violators)\\
\rowsep
\textbf{Shared reviewer pools.} Reviewer pools are shared across tracks or with journals of the same community, lists from earlier conferences are reused, or recruitment is coordinated so that no reviewer carries full loads in several places at once. & NeurIPS 2026 (pool shared across tracks); ACL Rolling Review 2025 (reported; pool shared with journals)\\
\midrule
\multicolumn{2}{@{}l}{\textbf{\emph{Residual: other rules on access to review}}}\\*
\textbf{Waiting periods and fewer submission windows.} Rejected or late-withdrawn papers must wait, often a year or one or more cycles, before resubmission; review cycles are lengthened and become fewer. A very low assessment can bar a paper from resubmission, although such rules are not always worded consistently. These limits apply to the paper itself; its authors may still submit other work. & VLDB 2027 (twelve months before resubmission); ACL Rolling Review 2025 (longer and fewer cycles)\\
\rowsep
\textbf{Venue capacity limits.} The number of papers reviewed or presented is tied to the reviewing capacity or slots available. A limit on presentation slots or on guaranteed decision times does not by itself limit access to peer review. & NeurIPS 2026 (journal track: presentation capacity); AISTATS 2027 (journal track: selection if capacity is exceeded)\\
\rowsep
\textbf{Weighted quotas.} The cost of a submission against an author's quota falls as the number of co-authors rises, and authors who also serve as reviewers or editors receive larger quotas. The documented case is the general quota of a journal linked to a conference route; as a rule of the journal, it is not counted as a cap of the conference. & NeurIPS 2026 (Reproducibility track, through the quota of a linked journal)\\
\rowsep
\textbf{Abstract pre-registration.} Full papers may be submitted only if a genuine abstract was registered by an earlier deadline, which some venues use to plan reviewing capacity, assign reviewers or spot out-of-scope papers. & FAccT 2026 (to plan reviewer capacity and expertise); VLDB 2027 (for assignment and scope checks)\\
\rowsep
\textbf{Verified author identities.} Complete profiles on the submission platform, persistent researcher identifiers and publication records for every author; incomplete or false profiles lead to desk rejection. Requirements that apply only to the publication of accepted papers are not included. & SIGMOD 2027 (ORCID for every author); CHI 2027 (ORCID and DBLP)\\
\rowsep
\textbf{Administrative prerequisites and automated compliance checks.} Rule-based systems validate submission metadata, reviewer commitments, author identifiers, resource accessibility or other technical requirements, and authors or reviewers receive reports on missing or inconsistent information. These checks do not necessarily use AI or assess scientific merit. Some venues also require administrative forms before a manuscript goes to reviewers. & CHI 2027 (pilot; automated completeness check); ICASSP 2024 (copyright form before review)\\
\rowsep
\textbf{Mandatory statements of AI use.} Authors must state whether and how they used generative AI, sometimes even when they did not; a missing or incomplete statement can lead to desk rejection. & CVPR 2027 (required even if no AI was used); FAccT 2027 (generative AI usage statement)\\
\rowsep
\textbf{Eligibility conditions on author teams.} Some tracks require a co-author with a non-academic affiliation, from a developing country or from an under-represented group; programme chairs may not submit; submissions from sanctioned entities are excluded. Not all of these conditions are motivated by reviewing load or capacity. & SIGMOD 2025 (Industrial track: an author with a non-academic affiliation); The Web Conference 2025 (Emerging World track: an author from a developing country)\\
\rowsep
\textbf{Author ranking of multiple submissions.} Authors with several submissions may rank them, giving chairs a side signal to target emergency reviews or re-examination. Rankings collected only for study and not used in decisions do not allocate reviewing attention. & ICML 2026 (voluntary; side signal for chairs); ICML 2023 (collected for study, not used in decisions)\\
\rowsep
\textbf{Minimum qualifications for reviewers and chairs.} Publication or experience thresholds for reviewers and area chairs, sometimes broadened, through self-nomination or reviewers from neighbouring communities, to enlarge the pool. Some thresholds are preferences or allow exceptions. & ICML 2026 (publication and experience thresholds); CHI 2027 (exceptions allowed)\\
\rowsep
\textbf{Algorithmic assignment of reviewers and chairs.} Keyword matching, affinity scores (some based on embeddings), optimisation and randomised assignment are used when papers are assigned, replacing or outweighing bidding in some processes and combined with bids or chairs' suggestions in others. Only some of these systems are identified as AI, and the analysis does not count software that assigns papers to reviewers as AI-assisted evaluation. & CHI 2027 (pilot; keyword matching replaces AC bidding); MICCAI 2025 (matching combined with bids)\\
\rowsep
\textbf{Limited LLM use permitted to reviewers.} Reviewers may use LLMs to polish their own wording, check grammar or look up public concepts, in some venues only for papers whose authors consent. Some rules forbid using them to generate review content or to process the submission; others only restrict tools that could compromise confidentiality. These rules state what reviewers may do and give no evidence of what was used or that an evaluation tool was deployed, so the analysis does not count them as AI-assisted evaluation. & CVPR 2026 (voluntary; grammar checks and public background); CHI 2027 (voluntary; editing and proofreading tools)\\
\rowsep
\textbf{Reviewer load targets and commitments.} Rules set targets, typical loads or hard limits. Reviewers may commit to a minimum and maximum number of papers, reduced loads may not be allowed, and loads may rise if submissions surge. & ICML 2026 (no reduced loads); KDD 2026 (load may rise if submissions surge)\\
\rowsep
\textbf{Rules on delegating reviews.} Sub-reviewers and delegation to external reviewers are banned or allowed only in exceptional circumstances. Elsewhere reviewers may work with secondary reviewers under their own responsibility, and unqualified reviewers may review only as secondary reviewers mentored by a qualified one. & IJCAI 2024 (delegation only in unforeseen circumstances); ACL Rolling Review 2026 (mentored secondary reviewers)\\
\rowsep
\textbf{Emergency reviewers.} Emergency reviewers, or a standing board of experienced reviewers, replace missing or substandard reviews late in the review period. Invalid reviews may be removed and replaced when a paper would otherwise fall below a minimum number of human reviews. & CHI 2027 (Emergency Review Board); ECCV 2026 (replacement or emergency reviews)\\
\rowsep
\textbf{Selective specialist ethics review and conditional acceptance.} Papers flagged for ethical concerns go to specialist reviewers or an ethics committee, whose comments inform the decision; acceptance can be conditional on changes checked before publication. This assigns additional review to selected papers and does not show a reduction in human work, so the analysis does not count it as review in stages (Supplementary Text, section~\ref{sec:S6}). & NeurIPS 2023 (specialist review of flagged papers); ACL 2026 (Industry track: conditional acceptance)\\
\rowsep
\textbf{Limits on what reviewers must read, request or write.} Reviewers need not read appendices, supplementary material, every revision or pages beyond a fixed limit, and are asked not to demand substantial new experiments; length limits are justified by reviewing load. Reviewers may also be asked to keep reviews concise and limited to points that could change the decision. & KDD 2025 (first eight content pages); ICLR 2027 (concise reviews)\\
\rowsep
\textbf{Appeals and reconsideration.} Authors may ask for desk rejections or decisions to be reconsidered on factual, clerical or procedural errors, or decisions are declared final and cannot be appealed. & CHI 2027 (reported; reconsideration for factual errors); FAccT 2025 (decisions final)\\
\end{longtable}
\vspace{-\baselineskip}
\tabnote{%
Measures are grouped by their primary mechanism and may span more than one policy group. The table includes operational access rules and enforcement provisions, as well as voluntary policies, pilots, opt-in experiments and practices described only in organisers' retrospective reports (`reported'). Measures are described generically, and each may apply in only some of its variants at any one venue. Two examples illustrate each measure when available. This is not a complete list of the venues that apply a specific policy. Labels in parentheses mark pilots, voluntary rules and reported practices. Years are edition years (for ACL Rolling Review, the year of the cycle); 2027 covers rules published by 2 November 2026. Source: Supplementary Table 3, which gives the venue, edition, details and verbatim evidence for every rule.
}
\endgroup

\section{Discussion and conclusion}\label{sec:discussion}

Between 2023 and 2026, the newer rules that ration peer review became common at the AI and computer-science conferences we followed. Integrity screening and early triage were already widespread in 2023, partly through long-standing rules, but the documented presence of the newer measures rose from under half of the editions to about seven in ten, and the 2027 calls published so far extend them further.

\textbf{An older shortage.} AAAI, IJCAI and WSDM already capped submissions in their 2023 editions~\citep{Li2025}, with caps dating from before ChatGPT's release. The newer measures spread later, as most of the institutions with per-author caps, sanctions or AI-assisted evaluation first documented them after 2023. Our catalogue cannot show whether generative AI drove this spread, although AI is itself a target of the rules. Integrity screening now includes detectors of AI-generated text, automated checks of references and bans on hidden prompts aimed at LLM reviewers (Table~\ref{tab:2}). Beyond these rules, reviewers' own use of LLMs may be shifting reviews towards appendices, which venues such as ICLR tell reviewers they need not read~\citep{Ghosh2026} (Supplementary Table 3).

\textbf{Who bears the costs.} Many of the measures place their costs on authors, although reviewers and chairs bear costs too. A per-author cap binds only authors with many submissions, but rules tied to authors' publication record reach newcomers~\citep{SinghChawla2026,Andreas2026}. AISTATS 2027 caps authors without an accepted paper at ICLR, ICML, NeurIPS or AISTATS at three submissions, and ICLR and CVPR 2027 allow each author only one submission without an eligible reviewer (Table~\ref{tab:2}; Supplementary Table 3). Such rules judge authors by their record before anyone has read their work, and may favour researchers already inside the networks from which venues draw their reviewers. At ICML 2026, a negligent reviewer or area chair could lose all of their papers (Table~\ref{tab:2}). Sanctions spread faster than any other measure, from 12\% to 52\% of editions, so about half of the editions of 2026 now have a written sanction rule; the catalogue does not show how often these rules are applied.

Caps can also displace demand rather than reduce it, because a paper turned away by one venue can be submitted to the next~\citep{Lawford2026,Fourie2026}. Our catalogue cannot establish whether caps reduce the aggregate demand for review or redirect submissions to other venues, and the different units in which venues count caps, per edition, per review cycle or per month (Table~\ref{tab:2}), make their effects hard to compare.

\textbf{Early decisions and appeals.} Triage and AI-assisted evaluation were present in 84\% and 8\% of the editions of 2026. Triage settles more decisions with less reading or before authors respond, whereas AI-assisted evaluation so far supplements human reviewers (Table~\ref{tab:2}). At AAAI-26, area chairs decided before any rebuttal which papers to reject, using at least two human reviews and one AI review~\citep{Biswas2026}, and CVPR 2027 can desk-reject papers that an expert reader cannot follow (Table~\ref{tab:2}). These desk rejections cannot be appealed, whereas authors can appeal those for insufficient quality at ICASSP, in every edition since 2023, and those for faulty references at ARR 2026 (Supplementary Table 3). The official pages we catalogued do not report how often full review would reverse an early rejection, although the catalogue was built to record rules, not outcomes.

\textbf{What venues could do.} Drawing on prior research, we propose four changes to how venues manage submissions and peer review. First, venues should publish a capacity account every cycle, with the numbers of submissions, qualified reviewers and area chairs, the load per reviewer, the rates of desk, early and quota-triggered rejection, and where AI tools were used, and should state each cap in comparable units. Second, triage and AI-assisted evaluation should be audited before they become permanent~\citep{Baumann2026}, for example by testing AI tools on papers seeded with known errors~\citep{Zubeldia2026} and sending a random sample of early rejections to full review, and authors should have a published route to contest early rejections and integrity flags that rest on errors. Third, venues should keep routes open for newcomers, such as mentoring for reviewers who do not yet qualify and exemptions when no author qualifies, and report how many submissions their eligibility rules exclude. Fourth, venues should coordinate. A shared, machine-readable register of caps, eligibility rules and sanctions, with common units, would let authors see the combined constraints they face and let venues measure displacement. The policy catalogue released with this article (Supplementary Table 3) is a first version of such a register. Coordination that shares data on unpublished papers or individual researchers, as ARR may do with other ACL venues to identify repeat low-quality submitters (Table~\ref{tab:2}), would need published rules on confidentiality and data protection. For its AI-assisted review pilots, AAAI has published rules that require paper content to remain confidential and prohibit its use for model training (Supplementary Table 3).

\textbf{Limitations.} This study has several limitations (Supplementary Text, section~\ref{sec:S6}).

\begin{itemize}
\item After extraction, we kept only the venue series that had rules for every edition from 2023 to 2026; the nine series left out are not a random subset, although adding them back changes the results little.
\item The catalogue records rules written on official public pages, so rules sent only by e-mail, shown only inside submission systems or applied without being announced are missed.
\item One language model (GPT-6.1 Sol High) extracted the rules and another (Jev 1.14) checked them. Agreement between the two models indicates how consistent the coding is, and it varied widely by category (Supplementary Text, section~\ref{sec:S6}); whether the coding is correct was checked by hand only for the measures and examples of Table~\ref{tab:2} and for one rule behind each measure of each edition (Supplementary Text, section~\ref{sec:S5}). These checks confirm that each extracted rule rests on a passage of a saved official page, but they cannot reveal rules that the extraction missed.
\item Missed rules are the main limitation for the trend, because they are more likely in older editions, whose pages may have been edited, moved or replaced (Supplementary Text, section~\ref{sec:S6}), although the number of documents read per edition was similar from 2023 to 2026.
\item To find as many official documents as possible, GPT-6.1 Sol Ultra searched in repeated passes (Supplementary Text, section~\ref{sec:S2}), and each edition was read twice. Because the first year searched is 2023, the catalogue cannot separate rules adopted before generative AI from rules adopted in response to it, and the 2027 figures are provisional and describe mostly the conferences that publish their rules early.
\end{itemize}

\textbf{Conclusion.} Between 2023 and 2026, the AI and computer-science conferences we followed increasingly wrote rules that ration peer review by deciding which work reaches expert readers. By 2026, about seven in ten editions capped submissions, charged fees or held lotteries, made authors review, sanctioned the papers of negligent reviewers or brought AI into evaluation. Generative AI is also a target of these rules, which now screen for AI-generated text, fabricated references and prompt injection. The framework of five policy groups and nine categories proposed here makes such rules comparable across venues and years. Like any other intervention, they should be published in comparable units, tested before they become permanent and agreed across venues, so that authors can see in advance which rules apply to their submissions.

\section*{Data and code availability}

The source inventory (Supplementary Table 1), the download log (Supplementary Table 2), the policy catalogue (Supplementary Table 3), the independent check (Supplementary Table 4), the corpus and study selection (Supplementary Table 5), the rationing measures by year (Supplementary Table 6) and the rationing measures by conference (Supplementary Table 7) are available in Zenodo at \url{https://zenodo.org/records/24221738}, together with a reproducibility package that holds the prompts, the extraction program, the policy catalogue with the recorded category decisions, the raw answers of the extraction model, the answers of the independent check and the analysis code (Supplementary Text, section~\ref{sec:S7}). The code and logs of the search, download, extraction runs and independent check, the raw answers of the independent check and the saved copies of third-party pages are available from the authors.

\section*{Use of generative AI}

In addition to the models described in Methods, we used Claude Opus 5.5 (Anthropic) to help draft the text and to assist with code development.

\bibliographystyle{unsrtnat}
\bibliography{references}

@article{Church2026,
  author  = {Church, Kenneth Ward},
  title   = {{Emerging trends: Too many submissions and too few qualified reviewers}},
  journal = {Natural Language Processing},
  volume  = {32},
  number  = {5},
  pages   = {676--688},
  year    = {2026},
  doi     = {10.1017/nlp.2026.10038}
}

@misc{Mohamed2019,
  author = {Mohamed, Shakir and Song, Dawn and Cho, Kyunghyun and others},
  title  = {{\#OurHatata: The Reviewing Process and Research Shaping ICLR in 2020}},
  year   = {2019},
  url    = {https://iclr-conf.medium.com/ourhatata-the-reviewing-process-and-research-shaping-iclr-in-2020-ea9e53eb4c46}
}

@misc{ICLR2026chairs,
  author = {{ICLR 2026 Program Chairs}},
  title  = {{A Retrospective on the ICLR 2026 Review Process}},
  year   = {2026},
  url    = {https://blog.iclr.cc/2026/03/31/a-retrospective-on-the-iclr-2026-review-process/}
}

@misc{NeurIPS2020chairs,
  author = {{NeurIPS 2020 Program Chairs}},
  title  = {{Reviewing is Underway!}},
  year   = {2020},
  url    = {https://neuripsconf.medium.com/reviewing-is-underway-a5532d4615ec}
}

@misc{RIKENAIP2026,
  author = {{RIKEN Center for Advanced Intelligence Project}},
  title  = {{81 Papers Accepted for NeurIPS 2026}},
  year   = {2026},
  url    = {https://aip.riken.jp/news/neurips2026/?lang=en}
}

@misc{Stelmakh2020,
  author = {Stelmakh, Ivan},
  title  = {{Experiments with the ICML 2020 Peer-Review Process}},
  year   = {2020},
  url    = {https://blog.ml.cmu.edu/2020/12/01/icml2020exp/}
}

@article{Kim2026,
  author  = {Kim, Sunnie S Y and Deng, Wesley Hanwen and Vaughan, Jennifer Wortman and others},
  title   = {{Use and Effects of LLMs in Peer Review: A Randomized Experiment and Survey at ICML 2026}},
  journal = {arXiv preprint arXiv:2609.19420},
  year    = {2026},
  url     = {https://arxiv.org/abs/2609.19420}
}

@article{SinghChawla2026,
  author  = {Singh Chawla, Dalmeet},
  title   = {{Inundated AI conferences impose submissions caps}},
  journal = {Nature},
  year    = {2026},
  doi     = {10.1038/d41586-026-03153-5}
}

@misc{Khalil2026,
  author = {Khalil, N},
  title  = {{ICLR went from 490 submissions to 62,000 in ten years}},
  year   = {2026},
  url    = {https://reviewer3.com/evidence/iclr-submissions-2027}
}

@article{Wang2026,
  author  = {Wang, Chenguang and Li, Ming and Braimah, Adebayo and others},
  title   = {{The Emerging AI Paper-Review Arms Race: Adversarial Co-Evolution in Scholarly Publishing}},
  journal = {arXiv preprint arXiv:2609.07713},
  year    = {2026},
  url     = {https://arxiv.org/abs/2609.07713}
}

@article{Gartenberg2026,
  author  = {Gartenberg, Claudine and Hasan, Sharique and Murray, Alex and others},
  title   = {{More Versus Better: Artificial Intelligence, Incentives, and the Emerging Crisis in Peer Review}},
  journal = {Organization Science},
  volume  = {37},
  number  = {3},
  pages   = {795--812},
  year    = {2026},
  doi     = {10.1287/orsc.2026.ed.v37.n3}
}

@misc{ICLR2022factsheet,
  author = {{International Conference on Learning Representations}},
  title  = {{ICLR 2022 Fact Sheet}},
  year   = {2022},
  url    = {https://iclr.cc/media/Press/ICLR_2022_Fact_Sheet.pdf}
}

@article{Hanson2024,
  author  = {Hanson, Mark A and G\'omez Barreiro, Pablo and Crosetto, Paolo and others},
  title   = {{The strain on scientific publishing}},
  journal = {Quantitative Science Studies},
  volume  = {5},
  number  = {4},
  pages   = {823--843},
  year    = {2024},
  doi     = {10.1162/qss_a_00327}
}

@misc{ARR2026,
  author = {{ACL Rolling Review}},
  title  = {{ACL sustainable reviewing policy}},
  year   = {2026},
  url    = {https://aclrollingreview.org/sustainable-reviewing-2026}
}

@misc{Andreas2026,
  author = {Andreas, J and {Van den Broeck}, G and Risteski, A and others},
  title  = {{Submission policies for ICLR 2027}},
  year   = {2026},
  url    = {https://blog.iclr.cc/2026/09/02/submission-policies-for-iclr-2027/}
}

@article{Biswas2026,
  author  = {Biswas, Joydeep and Schoepp, Sheila and Vasan, Gautham and others},
  title   = {{AI-Assisted Peer Review at Scale: The AAAI-26 AI Review Pilot}},
  journal = {arXiv preprint arXiv:2604.13940},
  year    = {2026},
  url     = {https://arxiv.org/abs/2604.13940}
}

@misc{AISTATS2027cfp,
  author = {{AISTATS 2027}},
  title  = {{Call for Papers: AISTATS 2027}},
  year   = {2026},
  url    = {https://virtual.aistats.org/Conferences/2027/CallForPapers}
}

@article{Kim2025,
  author  = {Kim, Jaeho and Lee, Yunseok and Lee, Seulki},
  title   = {{Position: The AI Conference Peer Review Crisis Demands Author Feedback and Reviewer Rewards}},
  journal = {arXiv preprint arXiv:2505.04966},
  year    = {2025},
  url     = {https://arxiv.org/abs/2505.04966}
}

@article{Chen2025,
  author  = {Chen, Nuo and Duan, Moming and Lin, Andre Huikai and others},
  title   = {{Position: The Current AI Conference Model is Unsustainable! Diagnosing the Crisis of Centralized AI Conferences}},
  journal = {arXiv preprint arXiv:2508.04586},
  year    = {2025},
  url     = {https://arxiv.org/abs/2508.04586}
}

@article{Lawford2026,
  author  = {Lawford, Steve},
  title   = {{Submission quotas as self-screening when manuscript production is cheap}},
  journal = {arXiv preprint arXiv:2610.04688},
  year    = {2026},
  url     = {https://arxiv.org/abs/2610.04688}
}

@article{Shah2026,
  author  = {Shah, Nihar B.},
  title   = {{How Many Submissions May an Author Make? A Harmonic Quota for Submissions under Coauthorship}},
  journal = {arXiv preprint arXiv:2606.10293},
  year    = {2026},
  url     = {https://arxiv.org/abs/2606.10293}
}

@article{Li2025,
  author  = {Li, Xiaoyu and Song, Zhao and Zhang, Jiahao},
  title   = {{Accept More, Reject Less: Reducing up to 19\% Unnecessary Desk-Rejections over 11 Years of ICLR Data}},
  journal = {arXiv preprint arXiv:2506.20141},
  year    = {2025},
  url     = {https://arxiv.org/abs/2506.20141}
}

@article{Baumann2026,
  author  = {Baumann, Joachim and Pei, Jiaxin and Koyejo, Sanmi and others},
  title   = {{Stop Automating Peer Review Without Rigorous Evaluation}},
  journal = {arXiv preprint arXiv:2605.03202},
  year    = {2026},
  url     = {https://arxiv.org/abs/2605.03202}
}

@article{Arbuzov2026,
  author  = {Arbuzov, Mikhail L. and Mosbacker, Lee and Bei, Sisong},
  title   = {{Change the Funnel, Not Who May Submit: Engineering Peer Review for the Flood}},
  journal = {arXiv preprint arXiv:2611.01076},
  year    = {2026},
  url     = {https://arxiv.org/abs/2611.01076}
}

@article{Yang2026,
  author  = {Yang, Zongrui and Li, Haoyuan and Wang, Zhongsheng and others},
  title   = {{Can We Believe AI Peer Review?}},
  journal = {arXiv preprint arXiv:2610.19339},
  year    = {2026},
  url     = {https://arxiv.org/abs/2610.19339}
}

@article{Zubeldia2026,
  author  = {Zubeldia, \'I\~nigo and Bolliet, Boris and Villaescusa-Navarro, Francisco and others},
  title   = {{Auditing AI peer reviewers: a benchmark on real scientific papers}},
  journal = {arXiv preprint arXiv:2611.17052},
  year    = {2026},
  url     = {https://arxiv.org/abs/2611.17052}
}

@article{Nahar2025,
  author  = {Nahar, Mahjabin and Lee, Sian and Guillen, Rebekah and others},
  title   = {{Generative Artificial Intelligence Policies under the Microscope}},
  journal = {Communications of the ACM},
  volume  = {68},
  number  = {7},
  pages   = {29--33},
  year    = {2025},
  doi     = {10.1145/3720536}
}

@article{Mohapatra2026,
  author  = {Mohapatra, Arati and Pruthi, Danish},
  title   = {{Expectations and Practices around AI Disclosure in CS Research}},
  journal = {arXiv preprint arXiv:2608.23271},
  year    = {2026},
  url     = {https://arxiv.org/abs/2608.23271}
}

@article{Fichtl2026,
  author  = {Fichtl, Alexander M. and Ellinger, Lukas and Kelber, Josefin and others},
  title   = {{AI-Assisted Peer Review Across Research Communities: From Reviewer AI Policies to LLM Review Quality}},
  journal = {arXiv preprint arXiv:2608.03581},
  year    = {2026},
  url     = {https://arxiv.org/abs/2608.03581}
}

@article{Wagstaff2026,
  author  = {Wagstaff, Kiri L and Biswas, Joydeep and Merrill III, Erich and others},
  title   = {{AAAI-26 Dual Submissions: Novel Challenges}},
  journal = {arXiv preprint arXiv:2607.11918},
  year    = {2026},
  url     = {https://arxiv.org/abs/2607.11918}
}

@article{Fourie2026,
  author  = {Fourie, Johan},
  title   = {{The Price of Submission}},
  journal = {arXiv preprint arXiv:2608.14760},
  year    = {2026},
  url     = {https://arxiv.org/abs/2608.14760}
}

@article{Hanneke2026,
  author  = {Hanneke, Bj\"orn and Hering, Frederik and Pfeiffer, Jella and others},
  title   = {{Academic Publishing in the Age of Generative AI}},
  journal = {Business \& Information Systems Engineering},
  volume  = {68},
  number  = {4},
  pages   = {729--737},
  year    = {2026},
  doi     = {10.1007/s12599-026-01013-0}
}

@article{Bergstrom2026,
  author  = {Bergstrom, Carl T. and Gross, Kevin},
  title   = {{Screening, sorting, and the feedback cycles that imperil peer review}},
  journal = {PLOS Biology},
  volume  = {24},
  number  = {2},
  pages   = {e3003650},
  year    = {2026},
  doi     = {10.1371/journal.pbio.3003650}
}

@misc{Almeida2026,
  author       = {Almeida, Diogo},
  title        = {{Introducing System One models \& Jev}},
  howpublished = {TypeSafe AI blog},
  year         = {2026},
  url          = {https://typesafe.ai/blog/introducing-system-one-models-and-jev}
}

@article{Ghosh2026,
  author  = {Ghosh, Saptarshi and Saim, Mohammad and Jiang, Tianyu},
  title   = {{AI Reviews Are Biased Towards the Appendix}},
  journal = {arXiv preprint arXiv:2611.17811},
  year    = {2026},
  url     = {https://arxiv.org/abs/2611.17811}
}

\clearpage
\setcounter{section}{0}
\setcounter{table}{0}
\setcounter{figure}{0}
\renewcommand{\thesection}{S\arabic{section}}
\renewcommand{\thetable}{S\arabic{table}}
\renewcommand{\thefigure}{S\arabic{figure}}
\renewcommand{\theHsection}{S\arabic{section}}
\renewcommand{\theHtable}{S\arabic{table}}
\renewcommand{\theHfigure}{S\arabic{figure}}

\begin{center}
  {\Large\bfseries Supplementary Text}\\[6pt]
  {\large Peer-review rationing at AI and computer-science conferences: policy trends, 2023--2026}\\[4pt]
  \emph{Alfredo Madrid-Garc\'{\i}a, Lifeng Han, Miguel Rujas, Beatriz Merino-Barbancho}
\end{center}

\paragraph{Contents}\mbox{}
\begin{itemize}
  \item[] \ref{sec:S1}. Venues and scope
  \item[] \ref{sec:S2}. Finding the official pages
  \item[] \ref{sec:S3}. Downloading and converting the pages
  \item[] \ref{sec:S4}. Extracting the policies
  \item[] \ref{sec:S5}. Independent check with a decision model
  \item[] \ref{sec:S6}. Limitations
  \item[] \ref{sec:S7}. Reproducibility package
  \item[] \ref{sec:S8}. Supplementary tables
\end{itemize}

\section{Venues and scope}\label{sec:S1}

\textbf{Venue selection.} The core of the catalogue is the seven conferences among the 20 publications with the highest h5-index in the Artificial Intelligence subcategory of Google Scholar Metrics. Around this core, we purposively selected further machine-learning and AI conferences and the leading venues of neighbouring areas of computing where research is also published at conferences (Supplementary Table 5). Comparing them with the core shows descriptively whether similar rationing measures occur outside AI (Supplementary Table 7).

\textbf{Scope of the automated pipeline.} Of the 180 series--year combinations, seven had no edition, so 173 editions were searched. ACL and ACL Rolling Review were searched separately but count as one institution. Each record is one policy in one track or reviewing cycle of one edition, labelled as governing paper tracks, workshops or other activities.

\textbf{Series analysed.} The nine series that the restriction to complete series leaves out are 3DV, AAMAS, ACM Multimedia, CIKM, COLM, ECML-PKDD, INTERSPEECH, SIGIR and WACV, each without extracted rules for at least one year from 2023 to 2026 (Supplementary Table 5). The restriction makes the years comparable, because each year from 2023 to 2026 covers the same 24 institutions plus ICCV or ECCV, and it keeps the series that were read best (section~\ref{sec:S6}).

\section{Finding the official pages}\label{sec:S2}

The search was run with OpenAI's Codex agent GPT-6.1 Sol Ultra on 28--30 October 2026 for the 2025--2027 editions; 2024 and 2023 were added in a later search on 30 October--1 November 2026. The agent received the list of conferences, a few example links and, as context, the draft manuscript and the draft policy table. It worked from five short prompts, which made an initial request, asked for further passes and extended the search to 2024 and 2023.

\textbf{Rules.} The agent was asked to focus only on official pages (i.e., conference websites and their archives, the websites of organising societies, official blogs and announcements, and documents that the organisers linked to), and excluded news reports and unofficial summaries. The inventory also includes the conferences' own records on OpenReview. Sites outside the conferences' listed domains, even when the organisers linked to them, were checked again before the extraction (section~\ref{sec:S4}).

\textbf{Output.} Duplicates were removed within each conference. The URLs that could not be read during the search are in a separate sheet of Supplementary Table 1 and were still downloaded (section~\ref{sec:S3}).

\section{Downloading and converting the pages}\label{sec:S3}

The download covered every URL in the inventory; its dates, the pages attempted and the result are in Methods (`Download') and Supplementary Table 2. Each web page was saved twice, with trafilatura, which keeps only the main content, and with Beautiful Soup and markdownify, the whole-page copy that the extraction read. The 23 pages saved in part have only the trafilatura copy; the extraction used a trafilatura copy for one page only, of a series not analysed, from which no policy was extracted.

\section{Extracting the policies}\label{sec:S4}

\textbf{Unit.} One request per conference edition and pass. Of the 180 series--year combinations, 154 had saved official material and were sent (Supplementary Table 5).

\textbf{Input.} Each request had three parts. First, the extraction prompt (its categories are those of Table~\ref{tab:1}), the job (conference, field, edition year and the cut-off date, 2 November 2026) and the documents. These were all pages saved for that edition plus the conference's general pages, as Beautiful Soup text and PDFs as text (limited to 50 pages). Pages with no substantive content, such as loading screens or `coming soon' notices, were not sent; their exclusion does not show that a rule was absent. Only official documents were sent (i.e., pages on the conference's listed domains and the sites and documents outside them that the authors reviewed and accepted). Of the 138 sites and documents reviewed, 107 were accepted; the 31 excluded include 25 third-party sites that official pages linked to, such as publishers' guidelines, codes of conduct, help pages and personal blogs (Supplementary Table 1).

\textbf{Model and settings.} Requests went to GPT-6.1 Sol High (model gpt-6.1-sol, reasoning effort `high') through the OpenAI Responses API, with no tools (the model had no web access) and Structured Outputs, which limit the answer to a fixed JSON schema. They were sent through the OpenAI Batch API in two independent passes of 154 identical requests, one per edition; all 308 requests ended with a valid answer.

\textbf{Output.} For each policy the model reports the track or cycle, the scope, a short description, one or more categories (Table~\ref{tab:1}), its strength, the verbatim quotations that state it, the reason the organisers give with its quotations and whether generative AI is given as the reason. Generative AI is coded as the reason only when a passage gives it as the reason.

\textbf{Checks in code.} Answers were validated against the schema, and every quotation was searched for in the document it cites. A policy without a category or without a verified quotation was rejected. A reason counts only when its own quotation is verified; otherwise that field is exported as unverified. Where the model assigned the residual category `other' together with one of the nine categories, `other' was dropped.

\textbf{Reproducibility.} Model outputs are not deterministic, so each edition was read twice and the saved responses are the reference. The policies of the second pass were matched to those of the first by the overlap of their quotations, their track and their categories. Repeats were dropped, keeping the first pass's version, and doubtful pairs were kept apart.

\textbf{Result.} The 308 answers give 3,539 policy records from 150 conference-editions of the 36 series; Supplementary Table 3 lists them all and marks the 2,936 records of the 27 series analysed (section~\ref{sec:S1}). A single reading would have missed about one policy in six. Thirteen other policies were left out because none of their quotations was a literal copy.

\section{Independent check with a decision model}\label{sec:S5}

A quotation can appear in the source and still not support the claim built on it, and categories can be misassigned. Each policy was therefore re-examined by Jev 1.14, a decision model from a different developer whose answers come with probabilities.

\textbf{What Jev saw.} Whether a policy is supported, is stated for the same track and people and applies to the edition was judged on the paragraphs around its quotations; everything else was judged on the verified quotations alone. Categories were asked without showing the extractor's labels or description.

\textbf{Questions.} Jev was asked whether the passage supports the policy, states it for the policy's track and people and, for policies resting on a general page or a page about another edition, shows that it applies to the edition; what kind of statement it makes and its scope; whether it states each category; whether it gives a reason for the rule and whether that reason is generative AI; and whether the rule is new or changed. Answers of 0.8 or more counted as yes, 0.2 or less as no, and values in between as unsure. A policy was flagged when Jev confidently disagreed with the extractor, or when the passage did not support it, concerned another track or other people, did not show the edition or lacked the description's numbers.

\textbf{Controls.} One hundred policies were paired with a passage from another edition, which Jev should not judge as supporting them. For recall, every document sent was split into windows, and Jev was asked whether each window states a rule of each category or gives generative AI as a reason; categories or reasons that the table lacks for that edition were listed as possible omissions.

\textbf{Result.} Of the 3,539 policies (Supplementary Table 4), 3,394 were judged supported by their passage and 140 partly; 5 were contradicted. None of the 100 planted negatives was judged fully supported (7 partly). Of the 75 policies coded as giving generative AI as the reason, Jev confirmed 37, was unsure about 35 and disagreed on 3. The recall check listed 171 possible omissions, 142 of them in the series analysed, mostly from general pages repeated across editions; they were not checked by hand. In all, 850 policies were flagged, 209 with the highest priority.

\textbf{Manual review.} One author read every measure and example of Table~\ref{tab:2} against the saved official pages. The same author also checked every measure of every edition in Supplementary Table 7. For each of its cells, one measure in one institution-edition, the reviewer read the verified quotation of the rule shown, with its link to the official page, and judged whether it sets that measure for a paper track of that edition. Two results were recorded as human decisions in the catalogue. First, software that assigns papers to reviewers, which the extraction prompt gave as an example of AI tools for evaluators, is not counted as AI review or AI tools for evaluators, because it decides who reads a submission without changing how much human reading the submission receives. Second, selective ethics review of flagged papers and meetings on borderline papers add review to some papers and do not reduce human reading, so they are not counted as early triage, staged review or less rebuttal.

\section{Limitations}\label{sec:S6}

The catalogue describes what 27 conference series wrote on their official pages, as read by one language model and checked by a decision model. Its main limitations are set out below.

\textbf{Venues and period.} The 27 series analysed come from a purposive selection of 36 (section~\ref{sec:S1}). They are not a sample from a defined population, so the results describe these venues only and no statistical tests are reported; smaller and regional conferences may ration review differently. Fields were assigned by judgement, and some are small. Human--computer interaction and speech have one conference each (Supplementary Table 5).

\textbf{What the pages can show.} A rule published on an official page may not be enforced as written.

\textbf{Missing editions.} Of the nine series left out (section~\ref{sec:S1}), six had at least one edition whose pages could not be downloaded, and the other three held too little text or no 2023 edition. In the series analysed no 2023--2026 edition is missing, but eight 2027 editions are (Supplementary Table 5). Editions that were read can be incomplete too, as 3\% of the pages of the series analysed could not be downloaded (71 of 2,227), against 20\% in the series left out (118 of 591), mostly from sites that block automated access, do not answer or need JavaScript.

\textbf{Comparability across years.} Although 24 institutions are common to all years from 2023 to 2026, with the biennial ICCV and ECCV alternating (section~\ref{sec:S1}), the search was run in different passes for different years (section~\ref{sec:S2}), and the sites of older editions may have been edited, moved or replaced since the meeting, so their rules are more likely to be missed. Even so, the number of documents sent to the extraction model per series-edition was similar from 2023 to 2026, and download, extraction and checking were the same for all years.

\textbf{Search and conversion.} The extraction read the whole-page copy made with Beautiful Soup, which keeps menus and collapsed sections; rules shown only in images were missed. PDFs were read as text and cut at 50 pages, and 11 of the 217 were longer.

\textbf{Extraction and coding.} Each of the two extraction passes found policies that the other missed, so a further reading would probably have found a few more, and some of the pairs kept apart may describe the same rule twice (section~\ref{sec:S4}). A verified quotation shows only that the text is in the saved page; the category, scope, strength, edition or reason assigned to it may still be wrong. Whether a rule is new or changed could not be determined for most policies, so change is measured as presence by year. As coded, cross-venue coordination also holds the reuse of reviews across cycles and tracks of a single venue or service, so it is broader than its name. The 2027 rules of AISTATS and ICLR that randomly desk-reject submissions above a per-author quota fit the category of fees, lotteries or random rejection as defined, but can also be read as enforcing a cap; without them, the 2027 share for that category is 6\% rather than 18\%.

\textbf{Verification.} Because human checking did not cover a random sample or the whole catalogue (section~\ref{sec:S5}), the error rate of the other records is unknown. Human checking, like the check of quotations, covered only rules already extracted, so it tests precision but not recall. Completeness was tested only by the recall check, whose 142 possible omissions in the series analysed were not checked by hand, so how many rules were missed is also unknown (section~\ref{sec:S5}). Jev is a second model whose criteria follow the extraction prompt, so it cannot serve as a reference standard. Its agreement varied widely by category. For example, Jev confirmed 171 of the 183 per-author caps but only 135 of the 336 cross-venue rules (Supplementary Table 4). Counting a category only where Jev confirms it leaves the rise of the newer measures unchanged (Results), but lowers the share of editions with triage from 68\% and 84\% to 48\% and 64\%, and halves that with cross-venue coordination, from 60\% and 64\% to 28\% and 32\%.

\textbf{Counting choices.} The unit is the institution-edition, so pooled shares weight each series by its number of editions, and one policy is enough for an edition to count as having a measure. Counted as AI tools for evaluators, software that assigns papers to reviewers would put AI-assisted evaluation in 12\% of the editions of both 2023 and 2026, rather than 0\% and 8\%, and the newer measures would rise from 52\% rather than 44\% to 72\%; rules that only permit reviewers to use language models would put it in 8\% of the editions of 2025 and 20\% of those of 2026, rather than 4\% and 8\%, and the newer measures would reach 76\% rather than 72\% in 2026. Counted as rules of NeurIPS, the rules of TMLR would raise the editions with per-author caps in 2026 from 36\% to 40\%. Selective ethics review of flagged papers and meetings on borderline papers are not counted as review in stages, because they add review; counted as such, as the extraction coded them, early triage would be present in 72\%, 84\%, 88\% and 88\% of the editions of 2023 to 2026, rather than 68\%, 80\%, 84\% and 84\%. Table~\ref{tab:2} is a synthesis. Its rows come from grouping rules by judgement, so another grouping would give a different number of measures, and its inclusion criteria are broader than those of the main analysis. Topic modelling of the policy descriptions and quotations could derive these rows reproducibly and show how stable the grouping is. Supplementary Table 3 remains the full record.

\section{Reproducibility package}\label{sec:S7}

The package holds the prompts given to the search agent, as English translations of the original Spanish messages; the extraction prompt, schema, settings and program; the questions asked of Jev; the raw answers of the extraction model; the policy catalogue of all 36 series with the status of every edition; Jev's answers; and the recorded author decisions and code-audit corrections. From the catalogue and Jev's answers, its analysis code recomputes the corpus, the measures and the sensitivity analyses of Results and section~\ref{sec:S6}, Supplementary Table 6 and the counts of Supplementary Table 7, and it can be rerun on all 36 series. It does not compute the grouping of Table~\ref{tab:2}, which was made by judgement; the counts of the search and download, given in Supplementary Tables 1, 2 and 5; the agreement of Jev by category, given in Supplementary Table 4; or the count of PDFs above the page limit, which needs the saved pages. Its README lists the files. Rebuilding the catalogue or the independent check from the official pages needs the saved copies of third-party pages, the requests that contain them and Jev's raw answers. These are available from the authors, together with the search traces and the code and logs of the search, download, extraction runs and independent check. The package is available in Zenodo at \url{https://zenodo.org/records/24221738}.

\section{Supplementary tables}\label{sec:S8}

\textbf{Supplementary Table 1}. Official sources. The 2,619 links found for the 36 conference series and reviewing services searched and their 2023--2027 editions, the official links that could not be read during the search, and the sites and documents outside the conferences' listed domains that the authors reviewed. Sections~\ref{sec:S2} and~\ref{sec:S4}.

\textbf{Supplementary Table 2}. Pages downloaded. For each of the 2,818 pages whose download was attempted on 1--2 November 2026, its status, the last problem logged for the pages not saved or saved in part and whether its series was analysed. Section~\ref{sec:S3}.

\textbf{Supplementary Table 3}. Policies that allocate evaluation capacity. The 3,539 policy records of the 36 series searched, one per policy and track, each with its categories, scope, strength, stated reason, generative-AI coding and verbatim quotations; column Series analysed marks the 2,936 records of the 27 series analysed. Section~\ref{sec:S4}.

\textbf{Supplementary Table 4}. Independent check by a decision model. Jev's answers for each of the 3,539 policies extracted, the agreement for each check, the 100 negative controls and the possible omissions listed by the recall check. Section~\ref{sec:S5}.

\textbf{Supplementary Table 5}. Corpus: conference series and editions searched, and those analysed. The 36 series searched and their 180 series--year combinations from 2023 to 2027 and, for each series and edition, whether it was analysed and why, with the URLs found, pages saved, documents sent to the model and policies extracted. Its sheet Series selection lists the 27 series retained in the final analysis and the nine excluded, by field, with the reason and the editions affected. Section~\ref{sec:S1}.

\textbf{Supplementary Table 6}. Rationing measures by year. Institution-editions with at least one paper-track policy of each kind; n (\% of the year's institution-editions with extracted policies).

\textbf{Supplementary Table 7}. Rationing measures by conference. For each of the 26 institutions analysed, the number of institution-editions with at least one paper-track policy of each kind, and which editions they are. For each of the 1,497 policies counted, and for the 1,439 other policy records identified, it gives the verbatim quotation and a link to the official page. Its sheet Most relevant policies shows, for each measure in each edition, one policy with its quotation and link.

\end{document}